\documentclass[%
reprint,
superscriptaddress,
amsmath,amssymb,
aps,
pre,
floatfix,
longbibliography
]{revtex4-2}

\usepackage{times}
\usepackage{amstext}
\usepackage{graphicx}
\usepackage{color}
\usepackage{soul}
\usepackage{MnSymbol}
\usepackage{subfiles}
\usepackage{bm}
\usepackage{hyperref}
\usepackage{layouts}
\usepackage{enumitem}
\usepackage{natbib}
\usepackage{comment}
\usepackage{xcolor}
\usepackage{booktabs}
\usepackage{longtable}
\usepackage{supertabular}
\usepackage{placeins}
\usepackage{xspace}
\usepackage[normalem]{ulem}
\xspaceaddexceptions{]}

\newcommand{\Vz}{\bar{V}_z}

\newcommand{\Hagl}{H_{\mathrm{AGL}}}
\newcommand{\Emvz}{\mathbb{E}[\bar{V}_z]}
\newcommand{\Edvz}{\mathbb{E}[\delta{V_z}]}
\newcommand{\ttd}{T{-}T_d}

\DeclareRobustCommand{\paperunit}[1]{\ensuremath{\,#1}\xspace}
\newcommand{\myr}{\paperunit{\text{m}\,\text{yr}^{-1}}} 
\newcommand{\mmsyr}{\paperunit{\text{mm}\,\text{s}^{-1}\,\text{yr}^{-1}}} 
\newcommand{\mps}{\paperunit{\text{m}\,\text{s}^{-1}}} 
\newcommand{\degC}{\paperunit{^\circ\text{C}}} 
\newcommand{\degCyr}{\paperunit{^\circ\text{C}\,\text{yr}^{-1}}} 
\newcommand{\pct}{\paperunit{\text{\%}}} 
\newcommand{\Bunit}{\paperunit{\text{m}^2\,\text{s}^{-3}}} 

\begin{document}

\title{{Are thermals getting stronger? Insights from soaring data in a warming France}}

\author{C\'esar Hern\'andez-Aguayo}

\affiliation{Econophysics Lab, Institut Louis Bachelier, 28 Pl.~de la Bourse, Palais Brongniart, 75002 Paris, France}


\author{Michael Benzaquen}\email{michael.benzaquen@cfm.com}
\affiliation{Econophysics Lab, Institut Louis Bachelier, 28 Pl.~de la Bourse, Palais Brongniart, 75002 Paris, France}
\affiliation{Capital Fund Management, 23 Rue de l’Université, 75007 Paris, France}

\begin{abstract}
Paraglider pilots follow rising air; their flight logs record how it is changing. We combine French competition data with ERA5 reanalysis to quantify changes in summer thermals over 2010--2025 and compare sites with contrasting regional warming rates. At faster-warming sites, mostly in the Alps, midday thermal ceilings rose by 25\,m\,yr$^{-1}$, mean climb rates by 15\,mm\,s$^{-1}$\,yr$^{-1}$ and within-climb variability by 14\,mm\,s$^{-1}$\,yr$^{-1}$, consistent with higher, stronger and more turbulent thermals. At slower-warming sites, ceiling and variability trends were smaller, with no significant climb-rate trend. Within every terrain class, climb-rate trends were also steeper at faster-warming sites. Air dryness and boundary-layer depth track year-to-year thermal variations more closely than temperature alone, while adjusting separately for either variable or soil moisture accounts for roughly half of the ceiling and climb-rate trends, but only a quarter of the variability trend. Overall these findings reveal substantial changes in summer convection and establish soaring records
as a valuable record of individual thermals in a warming climate.
\end{abstract}

\date{\today}

\maketitle

\section{Introduction}
\label{sec:intro}
Europe is the fastest-warming continent: since the 1980s it has warmed about twice as fast as the global mean~\cite{C3S_ESOTC2024}, and its hot extremes have intensified faster still~\cite{Seneviratne2021,Vautard2023}. France is no exception~\cite{Ribes2022}, and the warming is far from uniform, with marked contrasts between regions and between lowlands and mountains~\cite{Ranasinghe2021,Pepin2015}. The summers have also become drier. Over land the relative humidity falls as the temperature increases~\cite{ByrneOGorman2018}, the soils dry out, and a dry soil returns more of the incoming energy as sensible heat~\cite{Seneviratne2010}. During the heatwaves of 2003 and 2010 this drying and the heat stored in the boundary layer reinforced each other from one day to the next~\cite{Miralles2014}.

Atmospheric thermal convection sits at the center of this chain. Thermals are plumes of warm air that rise from sun-heated ground and carry heat, moisture and pollutants through the boundary layer~\cite{LenschowStephens1980,Stull1988}. Their vertical velocity scales with the surface buoyancy flux and with the depth of the layer~\cite{Deardorff1970}, and their top is set by the height of the layer or of the cloud base. When the soil is moist, a larger share of the available surface energy can go into evaporation, leaving less to heat the air near the ground. As soils dry, more energy can be released as sensible heat, strengthening the buoyant updrafts~\cite{Seneviratne2010,Deardorff1970}. A warmer and drier surface is therefore expected to produce higher and possibly stronger thermals. Related global atmospheric changes have been measured in the past decades: at most European radiosonde stations the daytime boundary layer deepened between 1973 and 2010, together with a warmer and drier surface~\cite{Zhang2013}, clear-air turbulence at cruising altitudes has increased over the last 40 years~\cite{Prosser2023}, and the environments that favor deep moist convection have shifted~\cite{Taszarek2021}. At the scale of individual thermals, however, sustained observations are lacking. Radiosondes and reanalyses characterise boundary-layer depth~\cite{Guo2021}, but not individual updrafts. Weather and climate models generally parametrise these unresolved motions, for example with mass-flux schemes~\cite{Siebesma2007}. The observational gap is especially pronounced over mountains~\cite{Rotach2022}.

Soaring flyers help to bridge this gap. The GPS tracks of soaring birds have been used to estimate the wind and the strength of the updrafts~\cite{Treep2016}. Paraglider pilots exploit thermals using much the same strategy as birds~\cite{Akos2008}, but their flight logs provide more systematic and extensive sampling, making them valuable atmospheric sensors. They record their positions every second on flyable days and across many sites, sampling several thermals from near the ground to their tops. 
In an earlier study~\cite{paper1} (hereafter Paper~I), we turned the logs of the French distance competition into three observables of a thermal: its ceiling, its mean climb rate and the variability of vertical velocity within the climb. We showed how these depend on terrain, season and time of day, and which ERA5 variables predict them best. ERA5 is a global reanalysis that combines observations with a weather model to reconstruct past atmospheric conditions~\cite{ERA5:2020}. That study also noted, without pursuing it, that the climb rate and variability in the high mountains increased steadily over recent years. Subsequent work in the Swiss Alps provided an elegant and thorough demonstration of what paraglider logs can reveal about mountain atmospheres. Focusing on the Valais, the study derived sink polars for several glider types, carefully disentangled the effects of glider performance and pilot speed choice, and used the corrected flight logs to reconstruct airflow across the valley system—including the air between thermals, which climb measurements cannot capture~\cite{korner26}. Related work used pressure and GNSS altitudes recorded during flights to derive daily temperature profiles of the valley air~\cite{korner26b}.

Here we build on Paper~I to examine how summer thermals changed over time, whether those trends differ between sites with contrasting rates of regional warming, and how they relate to the weather during flown hours. To do so, we extend the flight-log record back to 2007 and introduce a local warming factor $c$, defined as each site’s warming per degree of global warming. Following the scaling with smoothed global mean temperature used in attribution studies~\cite{Philip2020}, we estimate $c$ for each site and compare sites above and below the median value of $c$, both overall and within each terrain class. 

In brief, the estimated trends in all three thermal observables were larger at the high-$c$ sites than at the low-$c$ sites. Weather-adjusted analyses associate a substantial fraction of the increases in thermal ceiling and mean climb rate with trends in the weather during flown summers, though the estimated fraction varies by weather variable.
The manuscript is organised as follows. Section~\ref{sec:data} describes the flight logs and ERA5 data, defines the thermal observables and local warming factor, and introduces the site groups. Section~\ref{sec:methods} presents the trend, correlation and weather-adjustment analyses. Section~\ref{sec:results} reports the trends across terrain and warming-factor groups, examines how the thermal observables relate to summer weather, and assesses how the trends change after accounting for that weather. Section~\ref{sec:conc} summarises the main findings and discusses their interpretation and limitations. Supporting figures and analyses, including checks on seasonality and the influence of the hot summers, are provided in the Appendix.

\section{Data}
\label{sec:data}
\begin{figure*}
 \centering
\includegraphics[width=\textwidth]{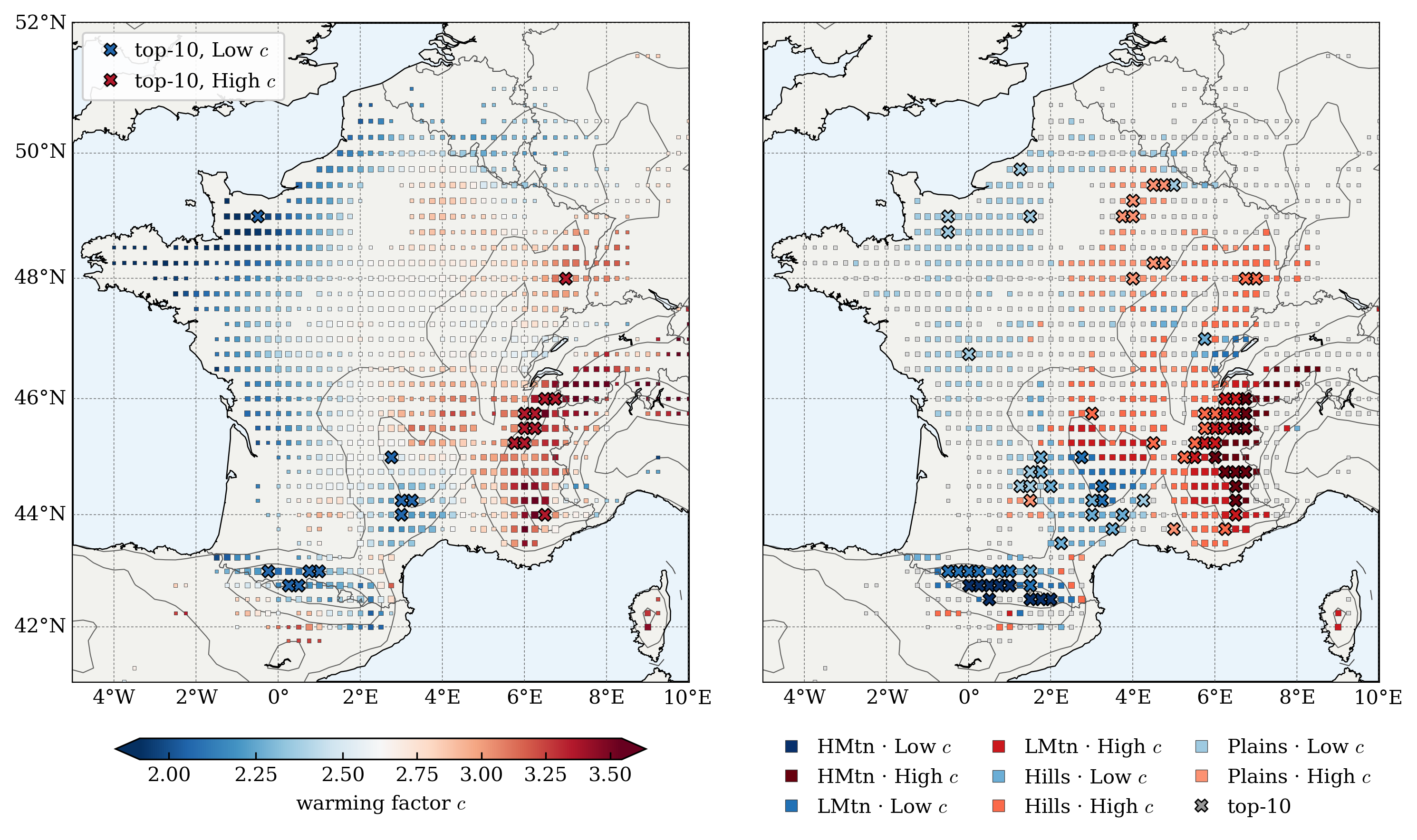}
\caption{Left: warming factor $c$ for the 1{,}115 active ERA5 cells. Colours indicate whether a cell lies below (blue) or at or above (red) the median warming factor {$\tilde c=2.61$}. Crosses mark the ten busiest cells in each bin. Right: the eight terrain $\times\,c$ groups, formed by splitting each terrain class of Paper~I at $\tilde c$. Colours indicate flown cells in each group (blues: low $c$; reds: high $c$; darker shades: higher terrain). Grey squares show active cells with fewer than 100 climbing segments. Crosses mark the ten busiest cells in each group. In both panels, square area scales with the logarithm of the number of climbing segments. Thin lines show the 300, 800 and 1500\,m elevation contours.}
\label{fig:c_map}
\end{figure*}

As in Paper~I, our analysis draws on two data sources: the flight logs of the French paragliding distance competition (FFVL CFD) and the ERA5 reanalysis~\cite{ERA5:2020}. Each flight is divided into search, climb and transition phases~\cite{vilpellet2026}; each climbing segment is then assigned to {a \emph{cell-hour}---that is one ERA5 grid cell ($0.25^\circ$) during one hour of one day in which at least one climb was recorded}. The full land-based record, beginning in 2007, contains {2{,}340{,}962} climbing segments from {156{,}989} flights. Here we focus on summer midday, when thermals are strongest: June--August, 12--15\,h solar time. This restriction yields {561{,}577} climbing segments from {57{,}224} flights, distributed across {75{,}500} cell-hours. For the fitted period, {2010--2025}, the corresponding totals are {555{,}478} segments and {73{,}228} cell-hours.

For each {cell-hour}, we compute three observables:
\begin{itemize}[leftmargin=*,itemsep=1pt]
  \item the thermal ceiling $\Hagl$, estimated as the highest altitude above ground reached by any climb during that cell-hour;
  \item the mean climb rate $\Emvz$, calculated by averaging the segments' mean vertical velocities $\Vz$ (note that, because a glider’s sink rate depends on air density, we correct each $V_z$ to the value the same glider would record in the same air at the reference density corresponding to 2000 m AMSL in the standard atmosphere~\cite{ISO2533}, see~\cite{korner26} for a more detailed explanation);
  \item the climb variability $\Edvz$, calculated by averaging the within-segment standard deviations of vertical velocity.
\end{itemize}

From the weather predictors of Paper~I we keep five ERA5 variables: the 2m temperature $\mathtt{t2m}$ (the warming reference), the dew-point depression $\ttd$ (a good proxy for the cloud-base height~\cite{Lawrence2005}), the boundary-layer height $\mathtt{blh}$ (a proxy for the ceiling of dry thermals), the surface buoyancy flux $B_0$ (the thermal forcing)~\footnote{The buoyancy flux measures the net density forcing at the surface by combining the effects of heat fluxes (temperature changes) and moisture fluxes (humidity) \citep{Stull1988}. $B_0 = (g/T_v)\,\overline{w'T_v'}$, with $\overline{w'T_v'} \simeq H/(\rho c_p) + 0.61\,T\,E/\rho$, where $H$ and $E$ are the upward ERA5 surface fluxes of sensible heat and of moisture and $T$, $T_v$ and $\rho$ are taken at 2m. A typical flown midday hour has $B_0 \approx 6\times10^{-3}$\Bunit.} and the soil moisture index of the top layer, $\mathrm{SMI}_1$. We average each variable over the cell-hours in which climbs were recorded, so that the variables describe the weather conditions under which the climbs occurred.

To characterise regional differences in warming, we estimate a local \emph{daytime-temperature warming factor}  $c$ for each ERA5 cell by regressing its annual mean daily maximum temperature $\bar T_y$ against an index of global warming {over 1990--2025}:
\begin{equation}\label{eq:c}
\bar T_y = cG_y + T_0 + r_y ,
\end{equation}
where  $G_y$ is the value in year $y$ of a smoothed index fitted to the global-mean surface-temperature anomaly in HadCRUT5~\cite{Morice2021} relative to 1861--1890, $T_0$ is the fitted temperature at $G_y=0$, and $r_y$ is the residual. The slope $c$ measures local warming per degree of global warming using annual mean daily maximum temperature rather than annual mean temperature, reflecting our focus on daytime thermal convection{{~\footnote{For example, $c=2.5$ means that a $1^\circ\mathrm{C}$ increase in global mean temperature implies a $2.5^\circ\mathrm{C}$ increase in the site's annual mean daily maximum temperature.}}}.
The left panel of Fig.~\ref{fig:c_map} shows $c$ for the 1{,}115 active land cells. Values range from 1.7 to 4.3 and generally increase from west to east: they are lowest near the Atlantic and in the south-west, and highest in the Alps, Jura and Vosges~\footnote{Regional amplification is also found for heat extremes: the climate-change-related increase in the intensity of the 2019 western European heatwaves was estimated to be two to three times the global mean warming~\cite{Vautard2020}.}. We divide the flown cells at their median warming factor, $\tilde c=2.61$, into low- and high-$c$ groups.  
Within each site group, we select its ten busiest cells as the \emph{top-10} sites (crosses in Fig.~\ref{fig:c_map}); these same cells are used to construct the yearly series further down.

To examine warming contrasts within terrain classes, we also split each class at the median $c$, giving eight \emph{terrain$\times c$} groups (right panel of Fig.~\ref{fig:c_map}). Together with the four terrain groups and two overall warming-factor groups, these make 14 complementary views of the flying sites. Some groups overlap: Plains$\cdot$Low $c$ is identical to Plains, and LMtn and high $c$ share seven of their ten top-10 cells. We therefore treat similar results across these groups as consistent patterns, not as independent evidence.
The high-$c$ sites are concentrated in the Alps (nine cells) and the Vosges (one); the low-$c$ sites are in the Pyrenees (five), the Massif Central (four) and Normandy (one). Their mean $c$ values are well separated, 3.27 and 2.21, respectively. Thus, the comparison captures a clear contrast in regional warming, while also reflecting the regions and flying communities represented in the logs. We interpret the results with that geographic structure in mind.

\section{Methods}
\label{sec:methods}
For each group of cells, we calculate one summer mean per year for each climbing observable and ERA5 variable. We fit linear trends to these annual series, compute Spearman rank correlations between the climbing observables and weather variables, and then refit each climbing-observable trend with one weather variable included as a covariate. This adjustment shows how much the estimated trend changes when accounting for that variable. The regressions use ordinary least squares (OLS), and all analyses use the 16 annual values from 2010--2025.

For an observable $Y \in \{\Hagl,\Emvz,\Edvz\}$ and a group of cells $g$, we define the yearly value $\bar Y_y$ as the mean across that group’s flown cell-hours during summer of year $y$:
\begin{equation}
  \bar Y_{y} = \frac{1}{N_{y}}\sum_{i=1}^{N_{y}} Y_i\,,\qquad
  \mathrm{SE}(\bar Y_{y}) = \frac{s_{y}}{\sqrt{N_{y}}}\,,
  \label{eq:yearly}
\end{equation}
where $N_y$ is the number of flown cell-hours, $Y_i$ is the value in cell-hour $i$, $s_y$ is the sample standard deviation of the $Y_i$, and $\mathrm{SE}(\bar Y_y)$ denotes the standard error of the yearly mean. For clarity, the group index $g$ is left implicit throughout.
To quantify how each observable changes over time, we fit an OLS linear regression to its yearly values:
\begin{equation}
\bar Y_y = a_0 + \gamma_0y + \varepsilon_Y,
\label{eq:trend}
\end{equation}
where $a_0$ is the intercept, $\gamma_0$ is the trend, expressed in units of $Y$ per year, and $\varepsilon_Y$ is the residual. The statistical significance of the fitted slope $\hat\gamma_0$ is assessed using a two-sided Student’s $t$ test of the null hypothesis of no linear trend ($\gamma_0=0$). We consider the trend statistically significant if $p<0.1$~\footnote{The test statistic is $t = \hat\gamma_0/\mathrm{SE}(\hat\gamma_0)$, where $\mathrm{SE}(\hat\gamma_0)$ is the standard error of the fitted slope. The two-sided $p$ value is $p = 2\,P(T > |t|)$, where $T$ follows Student’s $t$ distribution with $n-2 = 14$ degrees of freedom for the $n = 16$ yearly values.}.

The yearly means $X_y$ of the five weather variables are calculated over the same flown cell-hours and fitted using the same OLS linear model:
\begin{equation}
X_y = a_X + \tau y + \varepsilon_X,
\label{eq:trendX}
\end{equation}
where $\tau$ is the trend in the weather variable, expressed in units of $X$ per year, and $\varepsilon_X$ is the residual. 
To assess whether the climbing observables are associated with the weather variables, we use the Spearman rank correlation $\rho_S$~\cite{Spearman1904}. Based on ranks rather than the values themselves, it measures the strength and direction of a monotonic association while limiting the influence of extreme years. For each group and observable–weather pair, we calculate the correlations before and after removing the linear trends:
\begin{equation}
\rho_{\rm raw} = \rho_S(X_y, \bar Y_y),\qquad \rho_{\rm detr} = \rho_S(\varepsilon_X, \varepsilon_Y).
\label{eq:rho}
\end{equation}
The raw correlation includes both trends and year-to-year fluctuations, while the detrended correlation uses only the residuals from Eqs.~(\ref{eq:trend}) and (\ref{eq:trendX}), removing shared linear trends that could otherwise produce a spurious association. With 16 years, the approximate significance thresholds are $|\rho_S| \geq 0.43$ for $p<0.1$ and $|\rho_S| \geq 0.50$ for $p<0.05$.

Comparing the magnitudes of the two correlations helps distinguish several patterns. If both are high and $|\rho_{\rm raw}| \approx |\rho_{\rm detr}|$, the association persists after detrending and does not depend primarily on the trends. If $|\rho_{\rm raw}| > |\rho_{\rm detr}|$, the association weakens after detrending, suggesting that temporal trends contribute to the raw correlation. Conversely, if $|\rho_{\rm raw}| < |\rho_{\rm detr}|$, detrending reveals a stronger year-to-year association that the trends partly obscure. If both correlations are low, neither analysis provides evidence of a strong monotonic association.

Finally, to quantify how much of each climbing trend can be accounted for by changes in a weather variable, we add $X$ as a covariate to Eq.~(\ref{eq:trend}).
For each group, observable $Y$ and weather variable $X$, we fit
\begin{equation}
\bar Y_y = a_1 + \gamma_1y + bX_y + e_y
\label{eq:adjusted}
\end{equation}
where $a_1$, $\gamma_1$ and $b$ are estimated by OLS, and $e_y$ is the residual. The coefficient $\hat b$ measures the association between $Y$ and $X$ after accounting for their linear trends. The slope $\hat\gamma_1$ is the \emph{weather-adjusted trend}, interpreted as the trend in $Y$ at fixed~$X$. Comparing it with the raw slope $\hat\gamma_0$ quantifies how much the estimated climbing trend changes when $X$ is included.

Because the five weather variables are strongly correlated and the record is short, we include only one weather variable at a time, fitting a separate model for each~\footnote{Similar regression approaches have been used to distinguish the contributions of El Ni\~no, volcanic aerosols, solar variability and anthropogenic forcing to surface temperature, and to separate a linear trend from the signals of the solar cycle, the quasi-biennial oscillation and El Ni\~no in middle-atmosphere temperature.}, see also~\cite{Li2008,LeanRind2008}.
The slopes satisfy the identity
\begin{equation}
\hat\gamma_0 = \hat\gamma_1 + \hat b\hat\tau,
\label{eq:ovb}
\end{equation}
which states that the raw trend equals the weather-adjusted trend plus the contribution associated with the trend in $X$. In other words, the product $\hat b\hat\tau$ is the part of the raw trend that can be accounted for by changes in $X$. In what follows, we report $\hat\gamma_0$, $\hat\gamma_1$ and the  share of the raw trend attributable to $X$, defined as:
\begin{equation}
\text{share} = 1 - \frac{\hat\gamma_1}{\hat\gamma_0}
= \frac{\hat b\hat\tau}{\hat\gamma_0}.
\label{eq:share}
\end{equation}
A share of 0 means that $X$ accounts for none of the raw trend ($\hat\gamma_1=\hat\gamma_0$), while a share of 1 means that it accounts for the entire trend ($\hat\gamma_1=0$). 
We report the share as a percentage for every group, but interpret it only where {both the raw and the adjusted slopes, $\hat\gamma_0$ and $\hat\gamma_1$, are statistically significant ($p<0.1$).}
Note that the share can also be negative or exceed 1. For a positive raw trend ($\hat\gamma_0>0$), a negative share means that $X$ opposes the observed increase ($\hat b\,\hat\tau<0$), leaving a larger trend after adjustment ($\hat\gamma_1>\hat\gamma_0$). A share above 100\pct means that the contribution associated with $X$ exceeds the raw trend ($\hat b\,\hat\tau>\hat\gamma_0$), so the adjusted trend becomes negative ($\hat\gamma_1<0$).

\section{Results}
\label{sec:results}
\begin{figure*}[t]
 \centering
\includegraphics[width=\textwidth]{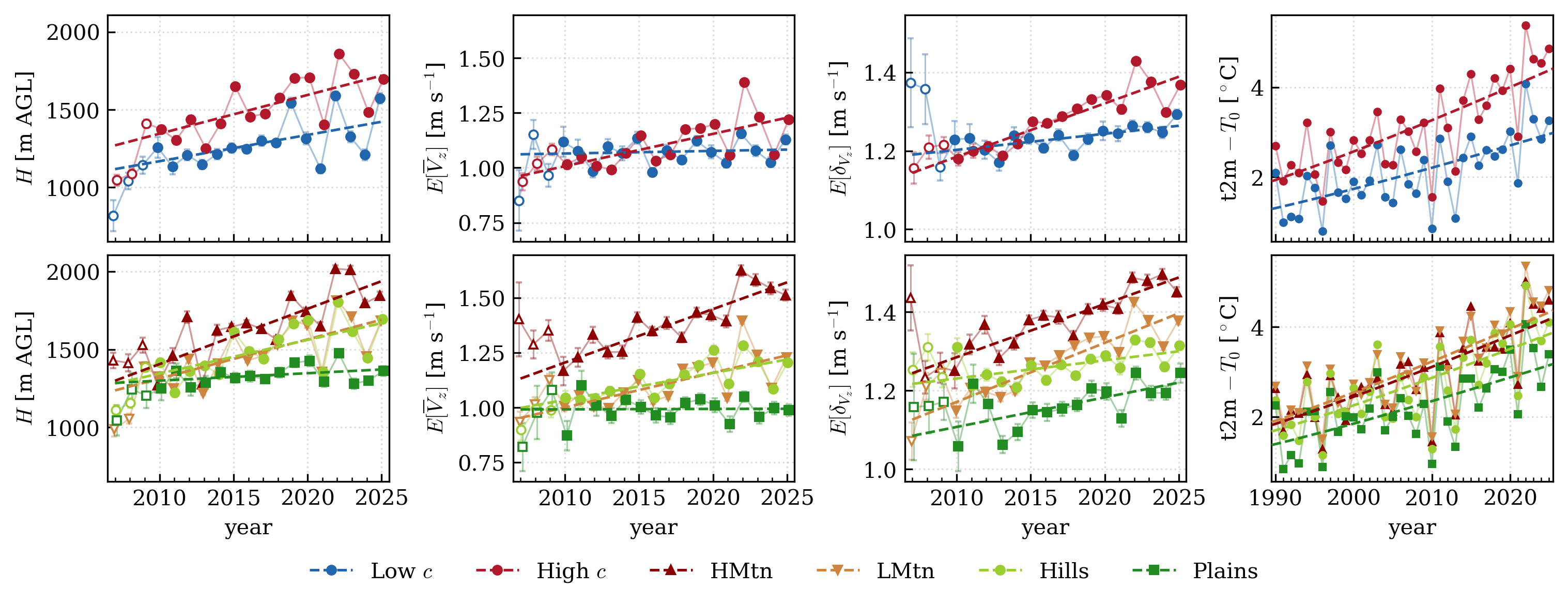}
\caption{Climbing observables and warming at the top-10 cells of the two warming-factor bins (top) and four terrain groups (bottom). First three columns: yearly summer means (June--August, 12--15\,h solar time) of the thermal ceiling $\Hagl$, mean climb rate $\Emvz$ and climb variability $\Edvz$, 2007--2025. Filled markers: fitted years (2010--2025); open markers: 2007--2009, excluded from the fits. Error bars: $\pm 1$ standard error of the yearly mean. Dashed lines: linear trends [Eq.~(\ref{eq:trend})], with slopes reported in the text. Last column: annual mean daily maximum 2\,m temperature at the same cells, calculated over all days of the year, 1990--2025, after subtracting the fitted intercept $T_0$ [Eq.~(\ref{eq:c})]. Dashed curves: the corresponding fits, $c\,G_y$. Subtracting $T_0$ removes fitted temperature offsets without changing the warming rates, highlighting the contrasts in $c$ shown in Fig.~\ref{fig:c_map}.}
\label{fig:trends_c-t2m}
\end{figure*}

We first examine trends in the three thermal observables, comparing high- and low-$c$ groups and terrain classes (Sec.~\ref{sec:r_trends}). We then explore how the observables covary with the weather during flown hours (Sec.~\ref{sec:S_corr}), before assessing how much of their trends can be accounted for by changes in these weather variables (Sec.~\ref{sec:w_regr}).

\subsection{Thermal trends and regional warming}
\label{sec:r_trends}
Figure~\ref{fig:trends_c-t2m} shows the yearly summer means $\bar Y_y$ of the three climbing observables and their linear fits [Eq.~(\ref{eq:trend})] for the two warming-factor bins (top row) and the four terrain groups (bottom row). At the high-$c$ sites, all three observables increased: the ceiling by $\hat\gamma_0 = 25\pm7$\myr, the mean climb rate by $15\pm5$\mmsyr and the climb variability by $14\pm2$\mmsyr (all with $p<0.05$). Over 2010--2025, these trends correspond to fitted increases of approximately 370 m, 0.22\mps and 0.20\mps, respectively, consistent with higher, stronger and more turbulent thermals. The hot and dry summer of 2022 stands out, particularly in the mean climb rate, which lies about 0.2\mps above the fitted line. At the low-$c$ sites, the ceiling also rose, by $17\pm7$\myr ($p<0.05$), but the mean climb rate showed no significant trend ($1\pm3$\mmsyr), and the variability increased by only $4\pm1$\mmsyr ($p<0.05$).

The four terrain groups (bottom row) show how these changes vary with terrain. In the high mountains, low mountains and Hills, the ceiling increased by $36\pm8$, $25\pm7$ and $22\pm7$\myr, respectively, and the mean climb rate by $24\pm3$, $16\pm5$ and $12\pm3$\mmsyr (all with $p<0.05$). These trends correspond to fitted increases of approximately 530, 380 and 320 m in ceiling and 0.37, 0.24 and 0.18\mps in climb rate over 2010--2025. In the Plains, neither observable showed a significant trend ($5\pm3$\myr and $0.2\pm3.0$\mmsyr). Climb variability, by contrast, increased in all four terrain groups: by $14\pm2$ and $15\pm2$\mmsyr in the high and low mountains, comparable to the high-$c$ group, and by $5\pm2$\mmsyr in the Hills and $8\pm3$\mmsyr in the Plains (all with $p<0.05$).

The last column of Fig.~\ref{fig:trends_c-t2m} shows the warming of the same cells. Subtracting the intercept $T_0$ shifts the temperature series onto a common reference, so that the fitted curves highlight differences in warming rather than temperature levels. Between 1990 and 2025, the fitted curves rise by 2.4\degC at the high-$c$ sites and 1.7\degC at the low-$c$ sites. Among the terrain groups, the high mountains, low mountains and Hills have nearly overlapping curves, with fitted warming of 2.1--2.4\degC, compared with 1.8\degC in the Plains.

Two further comparisons are presented in the Appendix. Splitting each terrain class at the median $c$ (Fig.~\ref{fig:txc_trends}, Appendix~\ref{ap:txc}) shows steeper climb-rate trends in the high-$c$ group in all four classes, but no consistent ordering for the ceiling or variability. Comparing the seasonal cycles of 2010--2017 and 2018--2025 (Fig.~\ref{fig:seasonal}, Appendix~\ref{ap:seasonal}) reveals a more pronounced upward shift in summer (June--August) than in spring (March--May), for all three observables and in every group.

\subsection{Correlations between thermals and  weather}
\label{sec:S_corr}
\begin{figure*}[t]
 \centering
\includegraphics[width=0.9\textwidth]{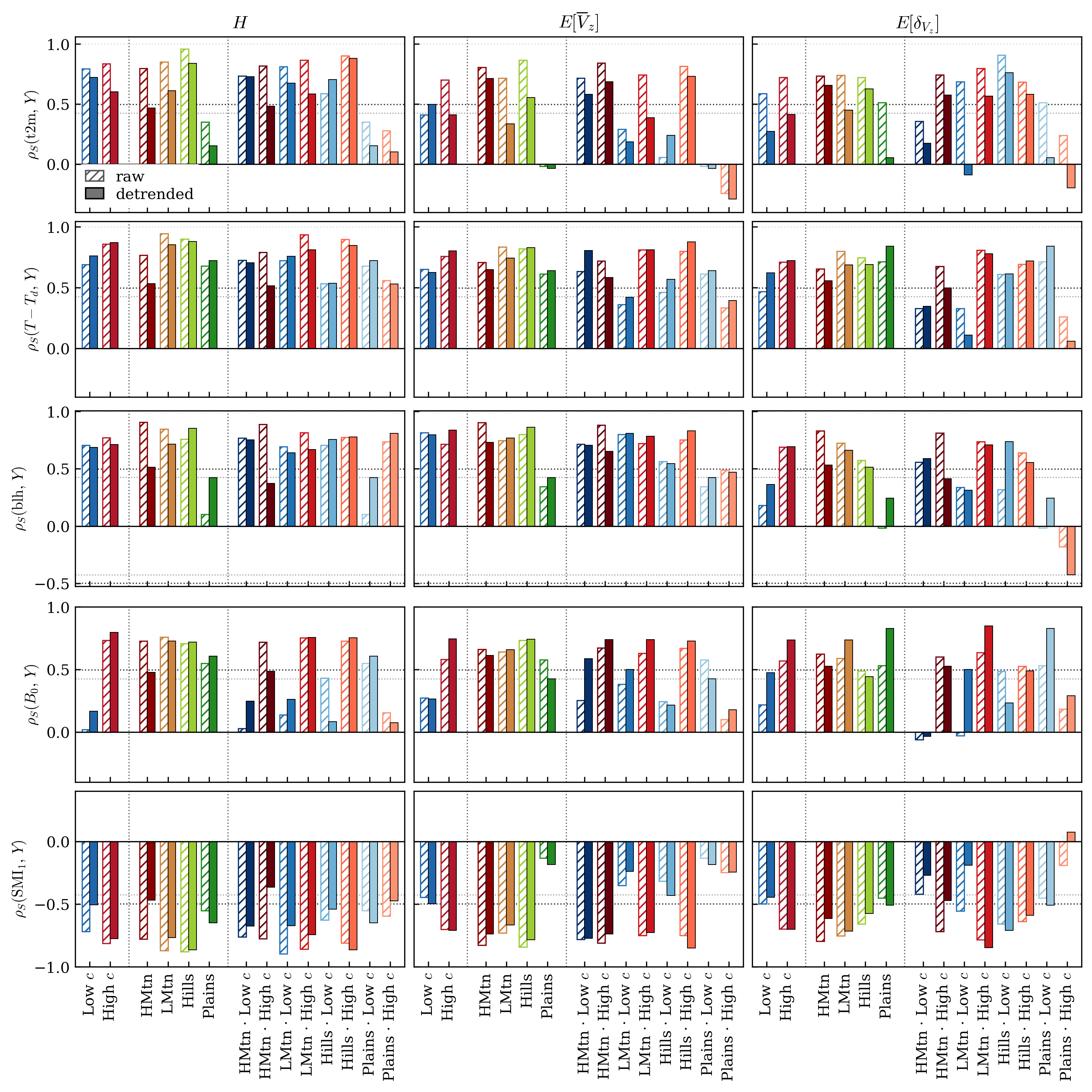}
\caption{Spearman correlations between yearly summer means of the climbing observables and five ERA5 weather variables, averaged over the same flown cell-hours, 2010--2025 ($n=16$). The 14 groups of cells comprise two warming-factor bins, four terrain groups and eight terrain $\times$ $c$ groups, separated by vertical dotted lines. Columns: thermal ceiling $\Hagl$, mean climb rate $\Emvz$ and climb variability $\Edvz$. Rows: $\mathtt{t2m}$, $\ttd$, $\mathtt{blh}$, $B_0$ and $\mathrm{SMI}_1$. Hatched bars: raw correlations. Filled bars: correlations after removing the linear trend from each series. Horizontal dotted lines mark the approximate significance thresholds for $n=16$: $|\rho_S|=0.43$ ($p=0.1$, light) and $0.50$ ($p=0.05$, dark).}
\label{fig:rho_detr}
\end{figure*}

Figure~\ref{fig:rho_detr} shows the raw (hatched bars) and detrended (filled bars) Spearman correlations between the yearly climbing observables and the five weather variables for the 14 groups. 
The yearly series of the four variables other than $\mathtt{t2m}$ at the same sites, over all summer midday hours since 1990, is shown in Fig.~\ref{fig:era5} (Appendix~\ref{ap:era5})~\footnote{We found consistent patterns in the trends over the flown hours of 2010--2025.}.
The raw correlations are generally strong, and most remain significant after detrending: 58 of the 70 detrended correlations for the ceiling, 51 for the climb rate and 48 for the variability have $p<0.1$. This shows that most correlations are not merely spurious associations arising from shared linear trends. All significant correlations have the expected sign: positive for $\mathtt{t2m}$, $\ttd$, $\mathtt{blh}$ and $B_0$, and negative for $\mathrm{SMI}_1$. The result for climb variability is particularly notable: its association with these variables is weak at the cell-hour scale ($|\rho_S| \lesssim 0.15$ in Paper~I), yet at the annual scale it covaries with the weather almost as strongly as the mean climb rate does.

The dew-point depression shows the most consistent detrended associations: its correlation is significant in 14, 12 and 11 of the 14 groups for the ceiling, climb rate and variability, respectively, followed by $\mathrm{SMI}_1$ (13, 10 and 11 groups), $\mathtt{blh}$ (11, 12 and 8) and $B_0$ (9, 11 and 11). Temperature shows significant detrended correlations in 11 groups for the ceiling, but only 6 and 7 for the climb rate and variability. For $\mathtt{t2m}$, the raw correlation is often stronger than the detrended one. In the low mountains, for example, the climb rate increased by 15.8\mmsyr and $\mathtt{t2m}$ by 0.21\degCyr. Their raw correlation is $\rho_{\rm raw}=0.71$, but falls to $\rho_{\rm detr}=0.34$ after detrending and is no longer significant, suggesting that shared trends contribute substantially to the raw association. By contrast, the climb-rate correlations with $\ttd$ and $\mathtt{blh}$ remain strong after detrending, with $\rho_{\rm detr}=0.65$--$0.86$ in the mountains, the Hills and at high $c$. Thus, air dryness and boundary-layer depth are more closely associated with year-to-year variations in thermal strength than temperature alone. Detrending can also reveal a stronger association. In the Plains, variability increased by 7.5\mmsyr, whereas $B_0$ showed no significant trend ($\hat\tau=(-0.017\pm0.022)\times10^{-3}\,\text{m}^2\,\text{s}^{-3}\,\text{yr}^{-1}$). Their correlation rises from $\rho_{\rm raw}=0.53$ to $\rho_{\rm detr}=0.83$, indicating a strong year-to-year association despite their different long-term behaviour.

Finally, the strength of the correlations varies across groups of cells. Associations are strongest in the high-$c$ groups, the mountains and the Hills, where nearly all detrended correlations are significant for all three observables. They are weaker in the Plains, where only $\ttd$ and, marginally, $B_0$ remain significantly correlated with the climb rate. Within the mountains and Hills, correlations are also weaker in the low-$c$ groups than in their high-$c$ counterparts. For example, the ceiling shows no significant detrended correlation with $B_0$ in the low-$c$ groups ($|\rho_{\rm detr}|\leq0.26$), compared with correlations of $0.49$--$0.76$ in the high-$c$ groups. Section~\ref{sec:w_regr} examines how much of the climbing trends can be accounted for by changes in each weather variable.

\subsection{Weather contributions to thermal trends}
\label{sec:w_regr}
\begin{figure*}[t]
 \centering
\includegraphics[width=0.9\textwidth]{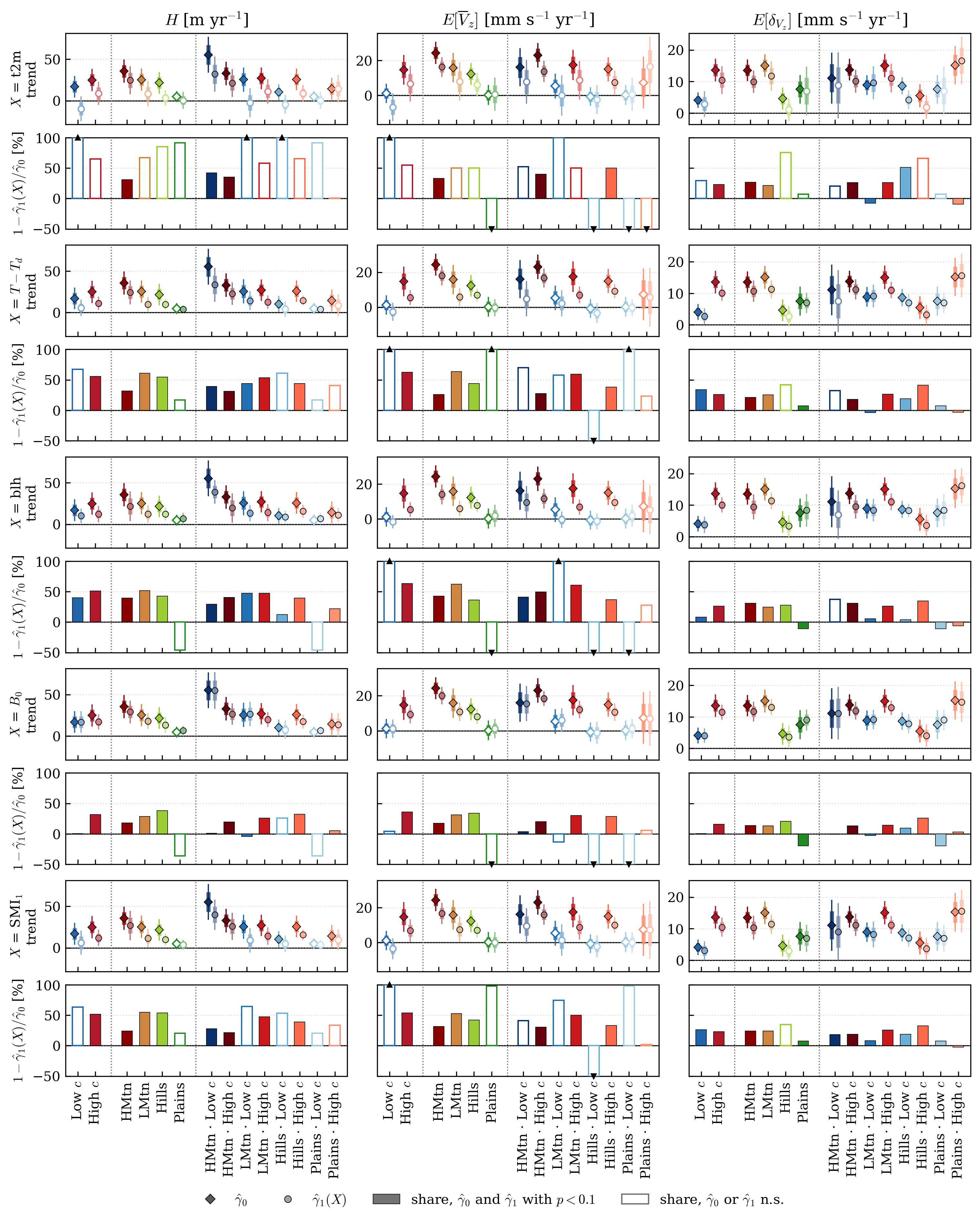}
\caption{Raw and weather-adjusted trends, and associated shares for the 14 groups of cells: two warming-factor bins, four terrain groups and eight terrain $\times$ $c$ groups, separated by dotted lines. Columns: thermal ceiling $\Hagl$, mean climb rate $\Emvz$ and climb variability $\Edvz$, with trend units given in the column headings. Each pair of rows corresponds to a separate adjustment for one ERA5 variable $X$: $\mathtt{t2m}$, $\ttd$, $\mathtt{blh}$, $B_0$ or $\mathrm{SMI}_1$. Upper row of each pair: diamonds show the raw trend $\hat\gamma_0$ [Eq.~(\ref{eq:trend})], repeated for each weather variable; lighter-shaded circles show the weather-adjusted trend $\hat\gamma_1$ [Eq.~(\ref{eq:adjusted})]. Thick error bars: $\pm 1$ standard error; thin error bars: 90\pct confidence intervals; filled markers: $p<0.1$. Lower row of each pair: share of the raw trend attributable to $X$ [Eq.~(\ref{eq:share})]. Filled bars indicate that both slopes have $p<0.1$; open bars indicate that at least one is not significant. Shares outside the displayed range ($-50$ to $+100$\pct) are truncated and marked with triangles; all such bars are open.}
\label{fig:adj_trends}
\end{figure*}

Figure~\ref{fig:adj_trends} compares the raw trends $\hat\gamma_0$ (diamonds), weather-adjusted trends $\hat\gamma_1$ (circles) and corresponding shares (bars, filled when both slopes are significant) for the 14 groups and five weather variables. In almost every group with a significant raw trend, including a weather variable in the regression [Eq.~(\ref{eq:adjusted})] reduces the estimated slope, placing the circle below the diamond.

At the high-$c$ sites, for example, the raw ceiling trend is $\hat\gamma_0=24.9$\myr. Including $\ttd$ reduces it to $\hat\gamma_1=11.1$\myr, giving a contribution of $\hat b\hat\tau=13.8$\myr: 55\pct of the raw trend can therefore be accounted for by increasing air dryness. Adjusting separately for boundary-layer height and soil moisture gives similar shares (51 and 52\pct, respectively). The share associated with $B_0$ is smaller (32\pct), despite its correlation with the climbing observables (Sec.~\ref{sec:S_corr});  {its own trend $\hat\tau$ over the flown hours is not significant at these sites {(Appendix~\ref{ap:era5})}}. 
The climb rate follows a similar pattern. Its raw trend of $\hat\gamma_0=14.7$\mmsyr falls to $\hat\gamma_1=5.5$\mmsyr after adjustment for $\ttd$. The corresponding contribution is $\hat b\hat\tau=9.2$\mmsyr, or 63\pct of the raw trend. The shares are 64\pct with $\mathtt{blh}$, 54\pct with $\mathrm{SMI}_1$ and 36\pct with $B_0$. By contrast, the variability trend ($\hat\gamma_0=13.6$\mmsyr) changes much less after weather adjustment. Including $\ttd$ reduces it to $\hat\gamma_1=10.1$\mmsyr, corresponding to a contribution of $3.5$\mmsyr and a share of 26\pct. The other four variables individually account for 16--26\pct. When $\mathtt{t2m}$ is included, the adjusted ceiling and climb-rate trends are no longer statistically significant. Their share bars are therefore left open, as in most other groups.

At the low-$c$ sites, the picture is different. The climb rate shows no significant raw trend ($\hat\gamma_0=1.2$\mmsyr), so all its share bars are open. The ceiling trend is $\hat\gamma_0=16.9$\myr, but remains significant after adjustment for only two weather variables: $\mathtt{blh}$ and $B_0$. Including $\mathtt{blh}$ reduces it to $\hat\gamma_1=10.2$\myr, giving a contribution of $\hat b\hat\tau=6.7$\myr, or 40\pct of the raw trend. Including $B_0$, by contrast, leaves the trend almost unchanged ($\hat\gamma_1=16.8$\myr, $\hat b\hat\tau=0.1$\myr), consistent with its lack of a significant trend or detrended correlation with the ceiling (Sec.~\ref{sec:S_corr}). The variability increased by only 4.1\mmsyr. Adjusting for $\ttd$ reduces this trend to $\hat\gamma_1=2.7$\mmsyr, giving a contribution of $\hat b\hat\tau=1.4$\mmsyr. Thus, increasing dew-point depression accounts for 34\pct of this smaller trend; a separate adjustment for soil moisture gives a share of 26\pct.

Among the terrain groups, the low mountains and Hills show patterns similar to the high-$c$ sites. In the low mountains, for example, adjusting for $\ttd$ reduces the ceiling trend from $\hat\gamma_0=25.2$\myr to $\hat\gamma_1=9.9$\myr, a contribution of $15.3$\myr, or 61\pct of the raw trend. Across these two groups, separate adjustments for $\ttd$, $\mathtt{blh}$, $\mathrm{SMI}_1$ and $B_0$ account for 29--61\pct of the ceiling trend and 31--63\pct of the climb-rate trend. The high mountains are the only main group in which the adjusted trends remain significant for all three climbing observables under every weather variable. The ceiling has the steepest raw trend of the six main groups ($\hat\gamma_0=35.6$\myr). Adjusting for $\mathtt{blh}$ reduces it to $\hat\gamma_1=21.6$\myr, giving a contribution of $14.0$\myr, or 39\pct~\footnote{In the high mountains, the boundary layer deepened by $\hat\tau=22.1$\myr, consistent in direction with the summertime deepening observed at most European radiosonde stations over 1973--2010~\cite{Zhang2013}.}.  Across the five weather variables, the shares range from 18--39\pct for the ceiling and 17--42\pct for the climb rate. In the Plains, by contrast, only the variability shows a significant raw trend ($\hat\gamma_0=7.5$\mmsyr). Here, the boundary layer became shallower {over the flown hours} ($\hat\tau=-6.7$\myr), and its associated contribution is negative ($\hat b\hat\tau=-0.8$\mmsyr). Adjusting for $\mathtt{blh}$ therefore increases the estimated variability trend to $\hat\gamma_1=8.3$\mmsyr, giving a share of $-11$\pct.

To summarise the results for the six main groups (the two warming-factor bins and four terrain groups), we calculate the median share across groups in which both the raw and adjusted slopes are significant. For the ceiling, the median shares are 55\pct with $\ttd$, 42\pct with $\mathtt{blh}$ and 53\pct with $\mathrm{SMI}_1$; the corresponding values are 53, 52 and 47\pct for the climb rate, and 25, 25 and 24\pct for the variability. Thus, in these groups, each variable separately accounts for roughly half of the ceiling and climb-rate increases, but only a quarter of the variability increase. The median shares associated with $B_0$ are smaller—29, 32 and 13\pct, respectively—and its trend $\hat\tau$ is not statistically significant in any of the six groups.

Finally, excluding the exceptionally hot summers of 2019 and 2022 reduces the estimated trends by a median of 17\pct for the ceiling, 19\pct for the climb rate and 10\pct for the variability across the six main groups. The weather-associated shares also generally decrease, indicating that these summers contribute both to the observed trends and to the portions accounted for by weather variables (Appendix~\ref{ap:hw}).

\section{Conclusions}
\label{sec:conc}
We used flight logs from the French paragliding distance competition to investigate changes in summer thermals across France. From the 2007--2025 record, we derived three observables—thermal ceiling, mean climb rate and vertical-velocity variability—and matched them to five ERA5 weather variables over the same flown cell-hours. We introduced a local warming factor $c$, defined as each site’s warming per degree of global warming, to compare thermal trends at fast- and slow-warming sites, both overall and within terrain classes. For each group of cells, we combined linear trends over 2010--2025 with raw and detrended correlations and weather-adjusted regressions to assess how much of the observed change can be accounted for by summer weather.

We found that summer thermals have indeed changed, with steeper upward trends in all three observables at the high-$c$ sites than at the low-$c$ sites. At the high-$c$ sites, mostly in the Alps, the midday ceiling rose by 25\myr, the mean climb rate by 15\mmsyr and the variability by 14\mmsyr, consistent with higher, stronger and more turbulent thermals. Over 2010--2025, these trends correspond to fitted increases of approximately 370 m, 0.22\mps and 0.20\mps, respectively. At the low-$c$ sites, the ceiling also rose, by 17\myr, but the climb rate showed no significant trend and the variability increased by only 4\mmsyr. Within each terrain class, the climb-rate trend was steeper in the high-$c$ group, whereas the ceiling and variability showed no consistent ordering. The seasonal comparison reveals a more pronounced upward shift in summer (June--August) than in spring (March--May), for all three observables and in each of the six main groups.

Paragliding distance records have been repeatedly broken over recent decades, but the most often cited explanations, like improvements in equipment and pilot skill, may not tell the whole story. Our results suggest that the atmosphere itself may also be lending a hand, with higher ceilings and stronger thermals providing more favourable conditions for long-distance flights.

The yearly means of the three climb observables are correlated with the dew-point depression, the boundary-layer height and the soil moisture, more consistently than with the temperature, and most of these correlations remain significant after detrending. All significant correlations have the expected sign, linking higher ceilings, stronger climbs and greater variability to drier air and soil and a deeper boundary layer. Over the study period, conditions during flown hours generally shifted in this direction: air and soil dried in every main group except the Plains, while the boundary layer deepened in the mountains and at the high-$c$ sites.
The weather-adjusted regressions quantify how much of each trend can be accounted for by changes in the weather variables. At the high-$c$ sites, for example, the dew-point depression contributes 13.8 of the 24.9\myr of the ceiling, a share of 55\pct. Over the main groups, about 50\pct of the rise of the ceiling and the climb rate, and about 25\pct of that of the variability, can be attributed to each of the three variables. In most groups the weather-adjusted trend remains significant; the high mountains are the only main group in which it does so  under each of the five weather adjustments.

These results should be interpreted in their regional context. The warming-factor bins largely contrast the Alps with the Pyrenees and Massif Central, so their differences may reflect region and flying community in addition to warming rate. This study is a first step towards using flight logs to investigate climate-related changes in atmospheric convection, with longer records and additional regions needed to establish how broadly the findings apply. It nevertheless shows that the existing record is already long enough to quantify changes at the scale of individual thermals, complementing the broader-scale information available from radiosondes and reanalyses.

Two extensions follow naturally. The first is to expand the record in time and space. Each new season lengthens the time series, while flight logs from other countries could broaden the range of warming factors beyond the $c=1.7$--$4.3$ sampled here. Including sites that warm more slowly than the global mean ($c<1$) would help test whether thermal changes are correspondingly smaller. A wider geographic sample could also provide comparisons between sites with similar terrain and different warming rates within the same region, helping to distinguish warming-related patterns from regional differences. The second extension concerns the horizontal structure of convection. Beyond their height and strength, the logs could help characterise the spatial distribution of thermals sampled by pilots: their typical separation, whether they cluster or form more regularly spaced patterns, and how this organization varies with terrain and weather. This would allow us to investigate whether changes in thermal strength are accompanied by changes in spacing, with implications for both convective transport and soaring conditions. We leave these questions for a forthcoming study.

\section{Acknowledgments}
We would like to thank Anna Lea Albright, Damien Challet, Matthieu Cristelli, Alexandre Darmon,  Matteo Di Sante and  J\"org Korner for fruitful discussions. 
This research was conducted within the Econophysics \& Complex Systems Research Chair, under the aegis of the Fondation du Risque and Capital Fund Management. To help with editing and overall polishing of the manuscript we used an AI-assisted writing tool, while all substantive ideas, analysis, and conclusions remain the responsibility of the authors.

\bibliography{refs}

\clearpage 

\onecolumngrid

\appendix
\label{AP:AP1}
\section{Supporting figures}
\label{sec:stats_tab}
This section provides supporting figures and additional analyses that complement the results presented in Sec.~\ref{sec:results}.

\subsection{Thermal trends of the terrain $\times$ $c$ groups}
\label{ap:txc}
\begin{figure}[h]
 \centering
\includegraphics[width=\textwidth]{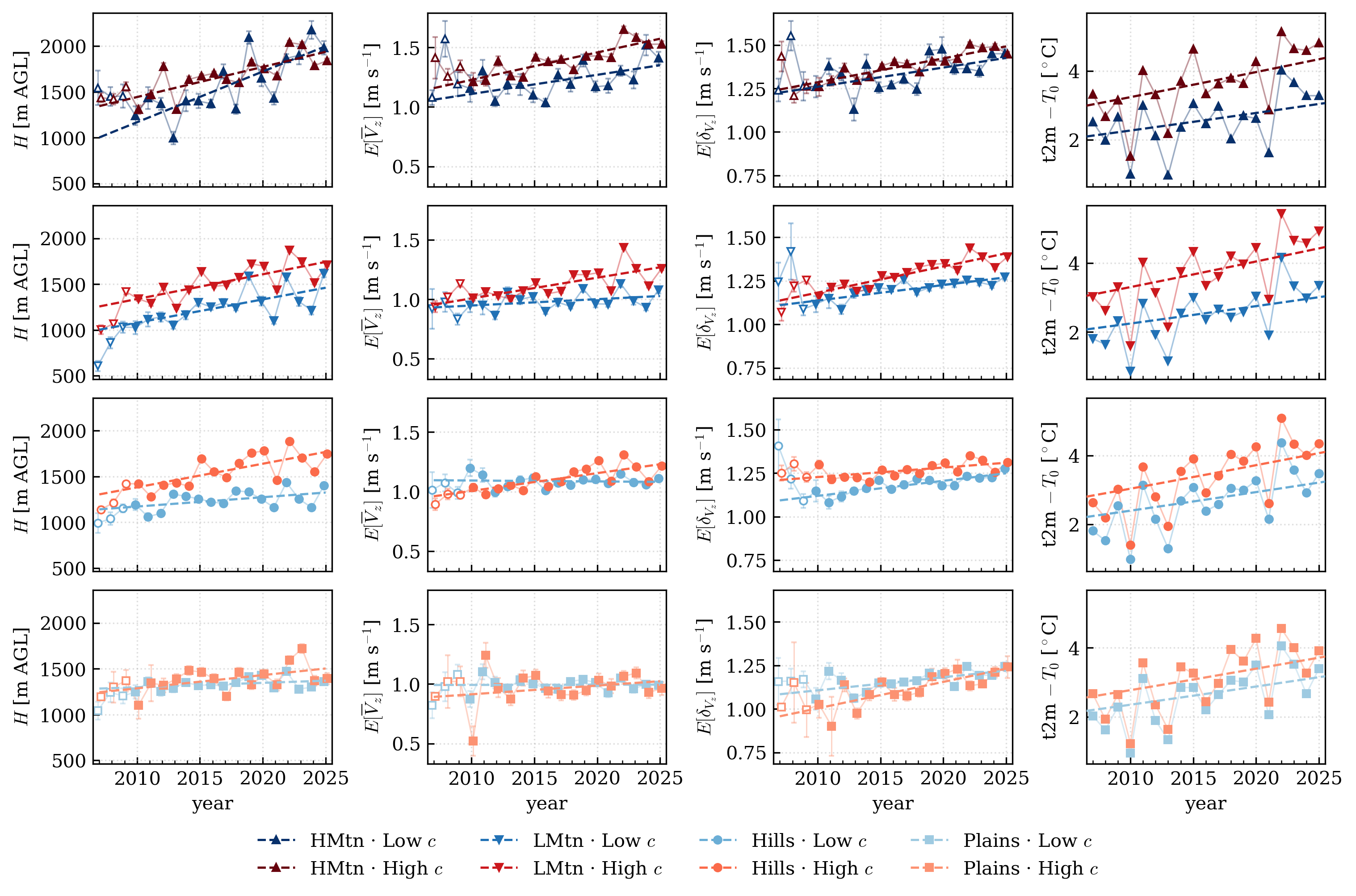}
\caption{Same as Fig.~\ref{fig:trends_c-t2m}, but for the eight terrain $\times$ $c$ groups. Rows: the four terrain classes, each with its low-$c$ (blue) and high-$c$ (red) group. The last column shows 2007--2025 only; the curves are the same fits $c\,G_y$ over 1990--2025.}
\label{fig:txc_trends}
\end{figure}

Figure~\ref{fig:txc_trends} repeats Fig.~\ref{fig:trends_c-t2m} for the eight terrain $\times$ $c$ groups, so that the two bins can be compared within one terrain class. The climb rate gives the clearest picture: the red lines (high $c$) are steeper than the blue ones (low $c$) in every class, with $23\pm4$ against $16\pm6$\mmsyr in the high mountains, $17\pm5$ against $5\pm4$\mmsyr in the low mountains, $15\pm4$ against $-1\pm3$\mmsyr in the Hills and $7\pm8$ against $0.2\pm3.0$\mmsyr in the Plains, where neither slope is significant. The ceiling shows this order only in the Hills ($26\pm7$ against $10\pm5$\myr) and in the Plains ($14\pm7$ against $5\pm3$\myr). In the low mountains the two groups have the same slope ($27\pm7$ and $26\pm8$\myr), and in the high mountains the low-$c$ group has the steeper one ($55\pm12$ against $33\pm8$\myr), although it has only nine cells and the largest uncertainty of all groups. As for the variability, it rose faster in the high-$c$ group in the high mountains, the low mountains and the Plains ($13.7\pm1.8$ against $11.1\pm4.5$\mmsyr, $15.0\pm2.0$ against $8.9\pm1.6$\mmsyr and $15.2\pm3.3$ against $7.5\pm2.5$\mmsyr), and more slowly in the Hills ($5.5\pm1.9$ against $8.6\pm1.4$\mmsyr). In the last column the high-$c$ curves rise faster than the low-$c$ ones.

\subsection{Changes in seasonal cycles}
\label{ap:seasonal}
\begin{figure*}[p]
 \centering
\includegraphics[width=\textwidth]{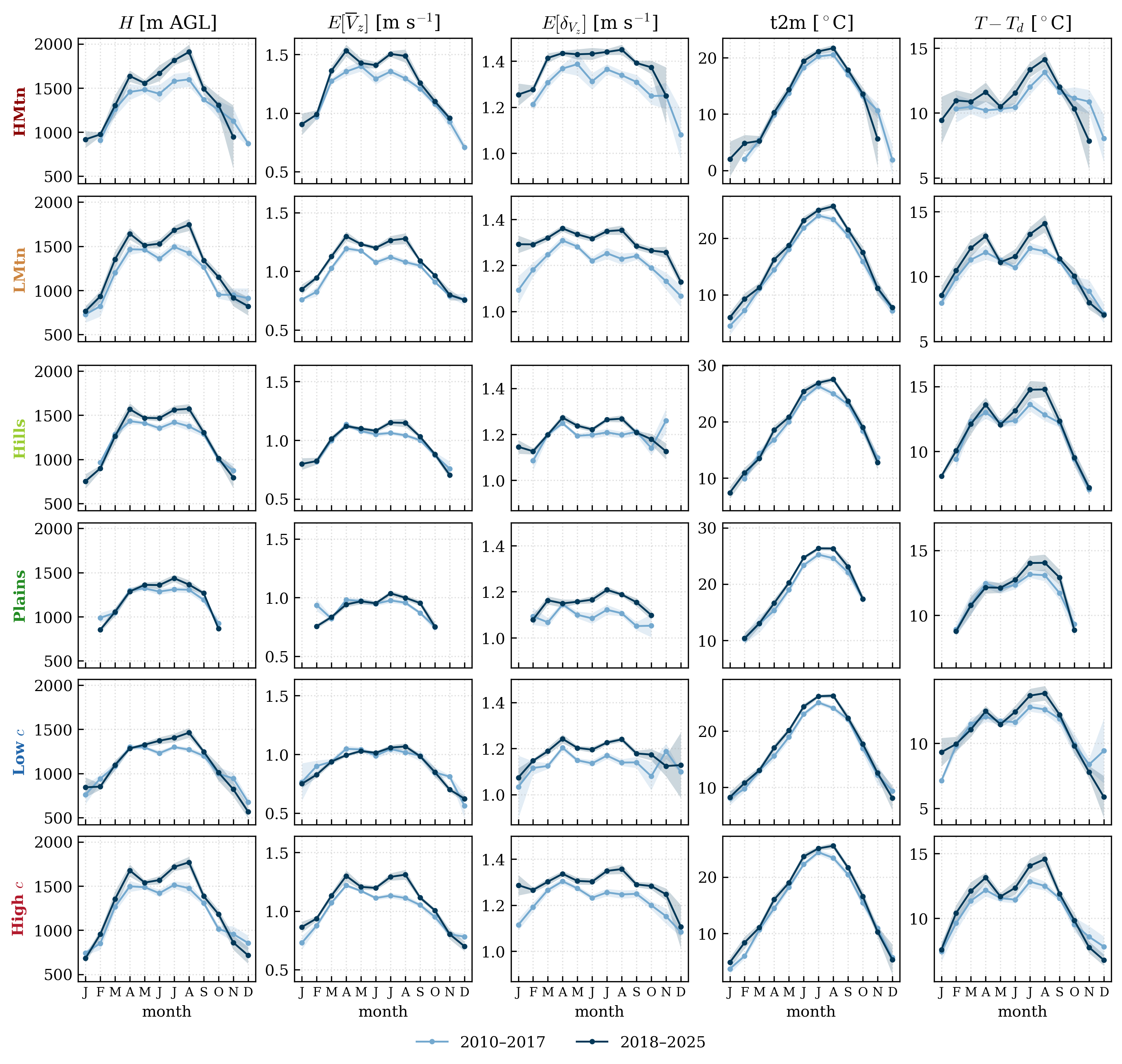}
\caption{Monthly cycle of the climbs and of two weather variables in two windows, 2010--2017 (light) and 2018--2025 (dark), at 12--15\,h solar time. Rows: the four terrain classes and the two warming-factor bins. Here each group contains all flown cells of its class, not only the top-10 sites. Columns: $\Hagl$, $\Emvz$, $\Edvz$, $\mathtt{t2m}$ and $\ttd$. Shaded bands: $\pm 1$ standard error across the years.}
\label{fig:seasonal}
\end{figure*}

Figure~\ref{fig:seasonal} compares the monthly cycle of the first eight fitted years, 2010--2017, with that of the last eight, 2018--2025, on all flown cells of each group. For the ceiling and the climb rate, the curve of 2018--2025 lies above that of 2010--2017 in the mountains and at high $c$, most clearly from June to August. At the high-$c$ sites the ceiling gained 215\,m in June--August against 107\,m in March--May, and the climb rate 0.15 against 0.06\mps. At the low-$c$ sites the ceiling gained 146\,m against 11\,m, whereas the two climb-rate curves nearly overlap, as in the Plains (a summer gain of 0.03--0.04\mps). The variability, by contrast, is higher in the second window in every group and in most months, by 0.05--0.11\mps in summer and 0.02--0.07\mps in spring. Turning to the weather variables, the two $\mathtt{t2m}$ curves nearly coincide, because the change between them, 1.1--1.6\degC in summer, is small compared with the seasonal cycle. The dew-point depression increased in summer by 1.4 and 1.0\degC at high and low $c$. Note that the months from November to February have few or no flown hours at some sites.

\subsection{{Trends of the weather variables}}
\label{ap:era5}
\begin{figure*}[h]
 \centering
\includegraphics[width=\textwidth]{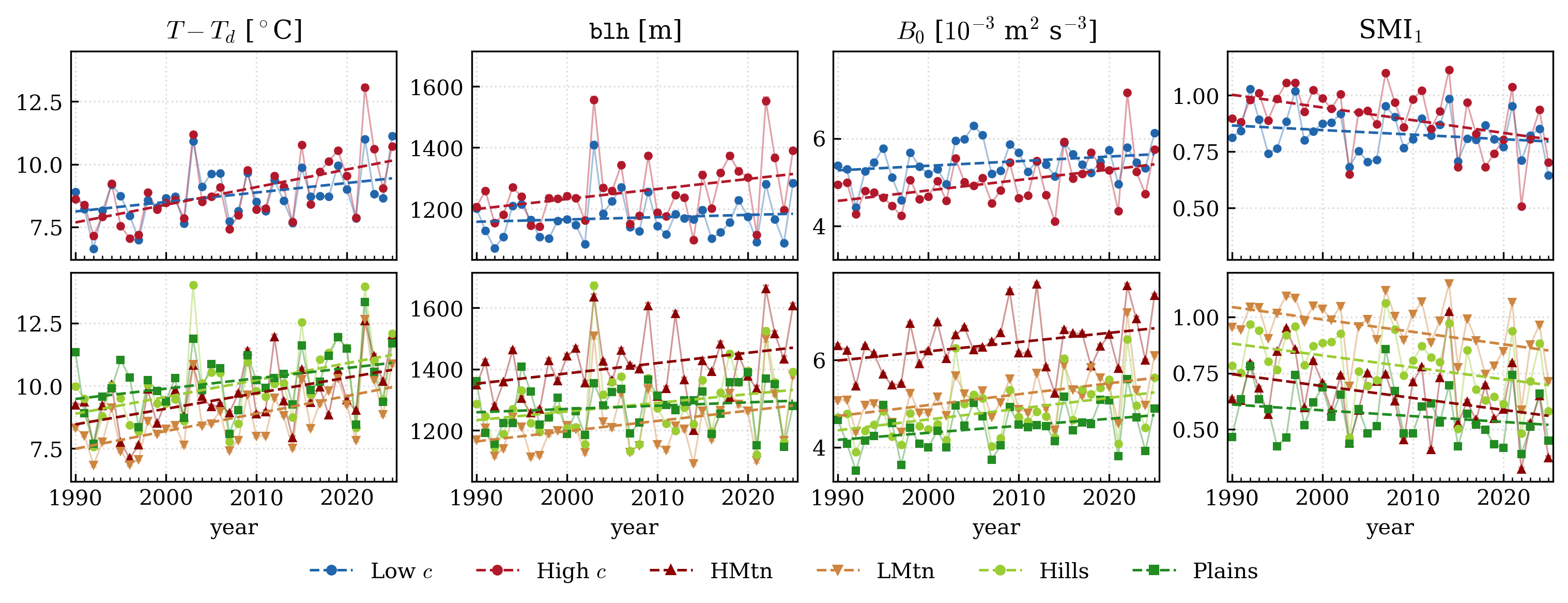}
\caption{Trends of the weather variables at the top-10 sites of the two warming-factor bins (top) and of the four terrain groups (bottom), 1990--2025: yearly means of $\ttd$, $\mathtt{blh}$, $B_0$ and $\mathrm{SMI}_1$ over all summer midday hours (June--August, 12--15\,h solar time). Error bars: $\pm 1$ standard error of the yearly mean. Dashed lines: linear fits over 1990--2025.}
\label{fig:era5}
\end{figure*}

Figure~\ref{fig:era5} shows the yearly means of four weather variables at the same sites over all summer midday hours, since 1990. Between 1990 and 2025 the air has become drier in every group, with $\ttd$ rising by 1.3--2.5\degC ($p<0.05$). The soil has become drier at high $c$, in the mountains and in the Hills, where $\mathrm{SMI}_1$ fell by about 0.2 ($p<0.05$), but not significantly at low $c$ or in the Plains. The boundary layer deepened only in the mountains and at high $c$, gaining about 115 m ($p<0.1$ or better). As for $B_0$, it increased in every group but the low-$c$ one, by $(0.6$--$0.9)\times10^{-3}$\Bunit ($p<0.05$).

Note that the series $X_y$ [Eq.~(\ref{eq:trendX})] used in the correlations of Fig.~\ref{fig:rho_detr} and in the regressions of Fig.~\ref{fig:adj_trends} are averaged over the flown hours of 2010--2025 only. They show the same pattern at a faster pace, except in the Plains: within these 16 summers $\ttd$ grew by 2.0--2.7\degC and $\mathrm{SMI}_1$ dropped by 0.2--0.4 ($p<0.1$ or better), and the boundary layer gained 210--330 m in the same groups as above ($p<0.05$), while $B_0$ has no significant slope in any group. These trends cover the recent years only, and they combine the change at the sites with the pilots' choice of flying days.

\subsection{Hot summers 2019 and 2022}
\label{ap:hw}
\begin{figure*}[t]
 \centering
\includegraphics[width=\textwidth]{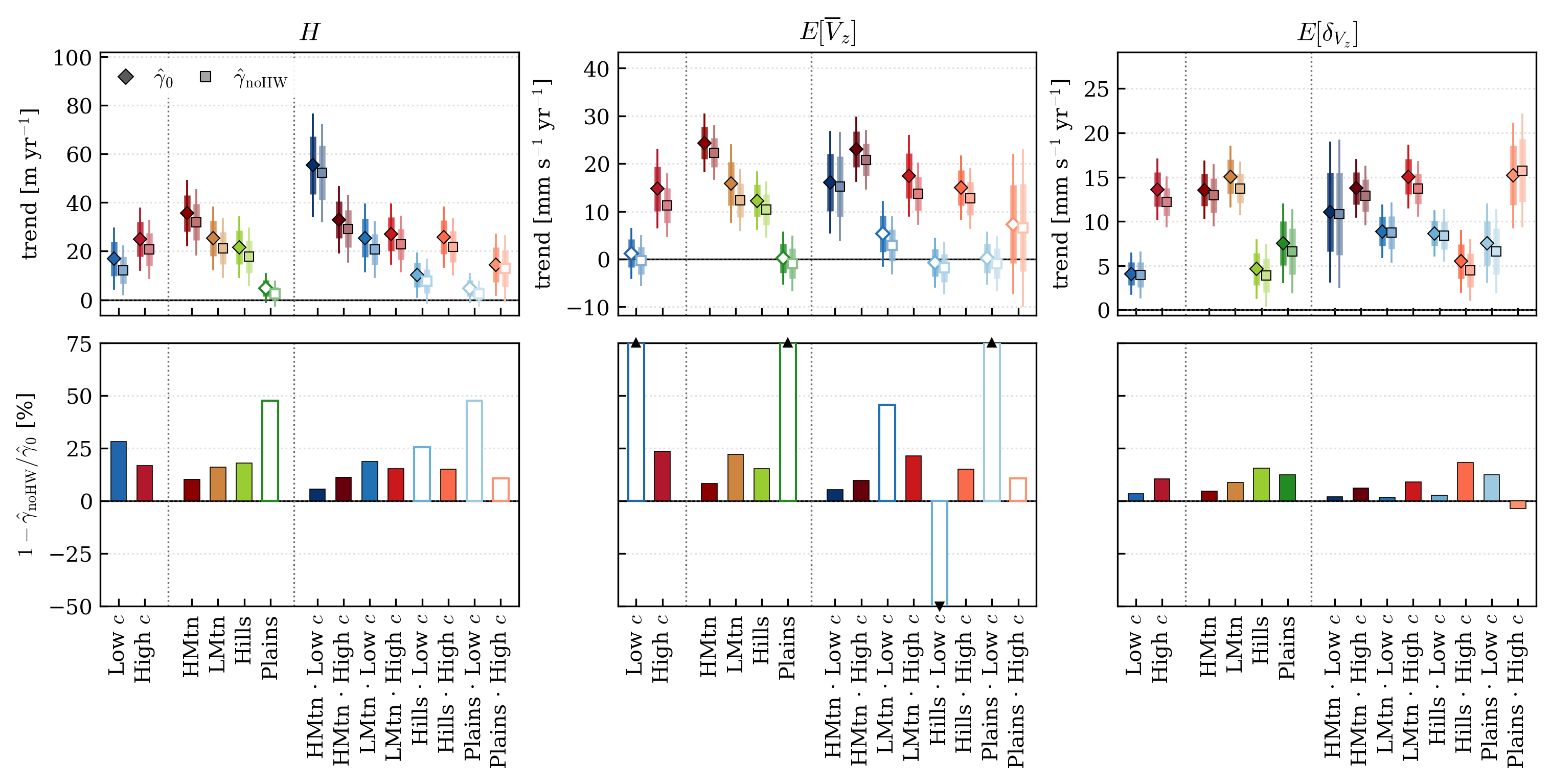}
\caption{Trends of the yearly climbing means, 2010--2025, with and without the hot summers 2019 and 2022, for the 14 groups of sites: two warming-factor bins, four terrain groups and eight terrain $\times$ $c$ groups, separated by dotted lines. Columns: $\Hagl$, $\Emvz$ and $\Edvz$. Upper row: diamonds show the trend of all 16 years, $\hat\gamma_0$; squares (lighter shade) show the trend of the 14 other years, $\hat\gamma_{\rm noHW}$. Thick bars: $\pm 1$ standard error; thin bars: 90\pct intervals; filled markers: significant at $p<0.1$. Lower row: relative change of the trend when the two summers are left out, $1-\hat\gamma_{\rm noHW}/\hat\gamma_0$. Filled bars: both $\hat\gamma_0$ and $\hat\gamma_{\rm noHW}$ have $p<0.1$; open bars: at least one of the two is not significant. Bars beyond the axis are cut at the edge and marked with a triangle ($\Emvz$ of Low $c$, the Plains, Plains\,$\cdot$\,Low $c$ and Hills\,$\cdot$\,Low $c$, where $\hat\gamma_0 \approx 0$).}
\label{fig:hw}
\end{figure*}

The 16 fitted years include two summers of exceptional heat in western Europe: 2019, with the record-breaking heatwaves of June and July~\cite{Vautard2020}, and 2022, the hottest European summer on record at the time~\cite{C3S_ESOTC2022}. To assess how much the trends depend on these two summers, we refit Eq.~(\ref{eq:trend}) on the 14 remaining years, obtaining the slope $\hat\gamma_{\rm noHW}$.

Figure~\ref{fig:hw} compares the original and refitted trends, $\hat\gamma_0$ and $\hat\gamma_{\rm noHW}$. Excluding the two summers lowers the slopes in almost every group, but only moderately. At the high-$c$ sites, for example, the ceiling slope falls from 24.9 to 20.7\myr and the climb-rate slope from 14.7 to 11.3\mmsyr; both remain significant. More generally, all 8 significant climb-rate slopes and all 14 significant variability slopes remain significant, as do 10 of the 12 significant ceiling slopes. Among the six main groups, the decrease is smallest in the high mountains (10\pct for the ceiling and 8\pct for the climb rate) and largest for the ceiling at low $c$ (28\pct). The variability is the least affected, with a median decrease of 10\pct across the six main groups, compared with 17\pct for the ceiling and 19\pct for the climb rate.

We also repeat the weather-adjusted regressions on the remaining 14 years. At the high-$c$ sites, adjusting for $\ttd$ reduces the ceiling trend from 20.7 to 9.7\myr, giving a contribution of 11.0\myr and a share of 53\pct, compared with 55\pct when all years are included. The corresponding share falls from 63 to 51\pct for the climb rate and from 26 to 16\pct for the variability.

Across the six main groups, we again calculate median shares over groups in which both the raw and adjusted slopes are significant. For separate adjustments with $\ttd$, $\mathtt{blh}$ and $\mathrm{SMI}_1$, these medians range from 30--49\pct for the ceiling, 34--42\pct for the climb rate and 14--17\pct for the variability, compared with 42--55\pct, 47--53\pct and 24--25\pct, respectively, with all years included. The median shares associated with $B_0$ fall to 16, 15 and 5\pct, respectively. Thus, excluding the two hot summers generally reduces both the raw trends and the shares accounted for by the weather variables, while most raw trends remain significant.

\end{document}